\documentclass[aps,prl,reprint,superscriptaddress,amsmath,amssymb]{revtex4-2}

\usepackage{mathtools,bm,braket}

\usepackage{graphicx,xcolor}
\usepackage{booktabs,dcolumn,siunitx}

\usepackage{tikz}
\usetikzlibrary{arrows.meta,backgrounds,calc,decorations.pathmorphing,
  decorations.pathreplacing,fit,matrix,positioning,shapes.geometric}
\usepackage{pgfplots}
\pgfplotsset{compat=1.18}

\usepackage{newfloat}
\DeclareFloatingEnvironment[name=Algorithm,fileext=loa,placement=tbp]{algorithm}
\usepackage{algpseudocode}
\usepackage{comment}
\usepackage{microtype}
\usepackage[hidelinks]{hyperref}
\usepackage{cleveref} 

\begin{document}

\title{Compact Matrix Product Operators for Higher-Dimensional Polarons in and out of Equilibrium}
\author{Zhangyu Yang}
\affiliation{School of Science and Engineering, The Chinese University of Hong Kong (Shenzhen), Longgang, Shenzhen 518172, Guangdong, People's Republic of China}

\author{Weitang Li}
\affiliation{School of Science and Engineering, The Chinese University of Hong Kong (Shenzhen), Longgang, Shenzhen 518172, Guangdong, People's Republic of China}

\author{Zhigang Shuai}
\email{shuaizhigang@cuhk.edu.cn}
\affiliation{School of Science and Engineering, The Chinese University of Hong Kong (Shenzhen), Longgang, Shenzhen 518172, Guangdong, People's Republic of China}
\affiliation{Key Lab of Organic Optoelectronics and Molecular Engineering of Ministry of Education, Department of Chemistry, Tsinghua University, Beijing 100084, People's Republic of China}

\author{Feng Chen}
\email{fchen@cuhk.edu.cn}
\affiliation{School of Science and Engineering, The Chinese University of Hong Kong (Shenzhen), Longgang, Shenzhen 518172, Guangdong, People's Republic of China}

\date{\today}

\begin{abstract}

Simulations of mobile quantum impurities in two and three
dimensions remain challenging, particularly at strong
coupling and out of equilibrium. Here we show that, in
the frame moving with the impurity, the all-to-all interactions
induced by impurity recoil possess a low-rank structure
that admits an exact and compact matrix product operator
representation. For Fermi and Fr\"ohlich polarons in
$d$ dimensions, the corresponding bond dimensions are
bounded by $d+4$ and $d+2$, respectively, independent
of the number of momentum modes. This enables
systematically improvable matrix product state simulations
of equilibrium properties, spectral functions, and
nonequilibrium dynamics in two and three dimensions.
We resolve the polaron--molecule transition and the
onset of Anderson orthogonality in two-dimensional
Fermi gases and reproduce diagrammatic Monte Carlo
benchmarks for Fr\"ohlich polarons. Finally, direct
real-time simulations of strongly driven Fermi polarons
in a three-dimensional $^{6}$Li gas obtain excellent agreement with the experimentally measured Rabi frequency and damping rate, including the regime where in-medium $T$-matrix theory substantially underestimates the damping.
\end{abstract}

\maketitle


\textit{Introduction.---} 
A mobile impurity dressed by excitations of its surrounding
medium forms a polaron, a paradigmatic example of an
emergent quasiparticle in quantum many-body
systems~\cite{Franchini2021,Massignan2026}.
Originally introduced to describe electrons coupled
to lattice vibrations in polar
crystals~\cite{Landau1933,Frohlich1954}, the polaron concept has provided fundamental insights into
mass renormalization and charge transport in
solids~\cite{Franchini2021,Zhou2019}. The realization of Fermi~\cite{Schirotzek2009} and Bose
polarons~\cite{Hu2016,Jorgensen2016} in ultracold quantum
gases has opened new avenues for exploring polaron--molecule
transitions~\cite{Parish2011,Ness2020} and the breakdown
of the quasiparticle picture~\cite{Yan2019,Scazza2022}.
More recently, advances in time-resolved spectroscopy
and coherent manipulation have enabled direct observations
of polaron formation~\cite{Cetina2016,Skou2021} and the
exploration of impurity dynamics far from
equilibrium~\cite{Scazza2017,Vivanco2025,Rautenberg2026}. In particular, experiments on strongly driven Fermi
polarons in a three-dimensional $^{6}$Li gas have revealed
a pronounced maximum in the damping rate of Rabi
oscillations at intermediate drive strengths~\cite{Vivanco2025}.
Although in-medium $T$-matrix theory predicts such a
maximum, it substantially underestimates the damping
rate at weak and intermediate drive strengths.
This discrepancy motivates a controlled, nonperturbative
description of mobile impurity dynamics at finite
temperature.

Variational approaches based on a small number of
particle--hole excitations have proven remarkably
successful in describing the ground-state properties
of Fermi polarons~\cite{Chevy2006,ParishLevinsen2013,Vlietinck2014}.
Their accuracy, however, becomes more difficult to
control in the heavy-impurity limit, where suppressed
impurity recoil leads to a proliferation of low-energy
particle--hole excitations~\cite{Schmidt2018,Chen2025}.
Quantum Monte Carlo methods provide accurate equilibrium
benchmarks~\cite{Prokofev2008,Vlietinck2013,Ardila2015,Hahn2018}.
However, extracting real-frequency spectra from
imaginary-time data requires ill-posed analytic
continuation~\cite{Jarrell1996}, while direct real-time
simulations are generally limited by the dynamical
sign problem~\cite{Cohen2015}.

In this Letter, we show that momentum conservation
provides a route to efficient matrix product state (MPS) simulations of mobile
quantum impurities in two and three dimensions. The
Lee--Low--Pines (LLP) transformation~\cite{Lee1953}
eliminates the impurity coordinate at the expense of
introducing all-to-all interactions between bath
momentum modes~\cite{Qu2026}. Our key observation
is that the recoil-induced interaction kernel has rank at most $d$
in $d$ spatial dimensions, allowing the transformed
Hamiltonian to be represented exactly as a remarkably
compact matrix product operator (MPO)~\cite{Lin2021}. For example, the MPO bond dimensions for Fermi and Fr\"ohlich polarons in $d$ dimensions are bounded by $d+4$ and $d+2$, respectively,
independent of the number of momentum modes.

We refer to this construction as LLP-MPO. Combined
with established MPS techniques, it provides direct
access to ground-state and finite-temperature properties,
real-frequency spectral functions, and nonequilibrium
dynamics without imposing a global cutoff on the number
of bath excitations.
We demonstrate the accuracy and versatility of LLP-MPO
for Fermi and Fr\"ohlich polarons in two and three
dimensions, obtaining excellent agreement with
diagrammatic Monte Carlo
benchmarks~\cite{Vlietinck2014,Hahn2018}.
For two-dimensional Fermi polarons, we determine the
mass-dependent polaron--molecule phase boundary and
capture the onset of Anderson orthogonality in the
heavy-impurity limit.
As a stringent test beyond equilibrium, we simulate
the magnetization dynamics of strongly driven Fermi
polarons in a three-dimensional $^{6}$Li
gas~\cite{Vivanco2025}.
Without adjustable model parameters, our real-time
simulations quantitatively reproduce both the measured
Rabi frequency and damping rate, even at weak and
intermediate drive strengths, where state-of-the-art in-medium
$T$-matrix theory substantially underestimates the
damping.

\begin{figure}[!t]
  \centering
  \includegraphics[width=\columnwidth]{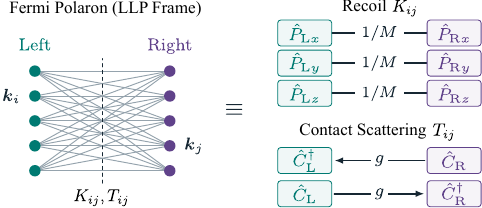}
  \caption{
 Low-rank decomposition of Fermi polaron interactions in the Lee–Low–Pines frame. The all-to-all couplings across the dashed cut reduce exactly to \(d\) recoil channels (\(K_{ij}\), \(d=3\) shown) and two contact scattering channels (\(T_{ij}\)), giving \(D_{\mathrm{MPO}}\leq d+4\).} \label{fig:llp-mpo}%
\end{figure}

\textit{Lee-Low-Pines matrix product operators.---}%
We first consider the Fermi polaron problem, in which an impurity of mass \(M\) moves through a \(d\)-dimensional ideal gas of fermions of mass \(m\). For a contact interaction of bare strength $g$, the laboratory-frame Hamiltonian reads ($\hbar=1$ unless displayed explicitly)
\begin{equation}
 \begin{aligned}
 \hat H={}&\frac{\hat{\bm p}_I^{\,2}}{2M}
          +\sum_{\mathbf{k}}\epsilon_{\mathbf{k}}\hat n_{\mathbf{k}}\\
          &+\frac{g}{\mathcal V}\sum_{{\mathbf{k}},{\mathbf{q}}}
          e^{i(\bm q-\bm k)\cdot\hat{\bm R}}
          \hat c_{\mathbf{k}}^\dagger\hat c_{\mathbf{q}} ,
 \end{aligned}
 \label{eq:fermi_lab}
\end{equation}
where $\hat{\bm R}$ and $\hat{\bm p}_I$ are the impurity position
and momentum, $\hat n_{\mathbf{k}}=\hat c_{\mathbf{k}}^\dagger\hat c_{\mathbf{k}}$,
$\epsilon_{\mathbf{k}}=\bm k^2/(2m)$, and $\mathcal V$ is the volume.
Each scattering event changes the bath momentum
$\hat{\bm P}_{\rm b}=\sum_\mathbf{k}\bm k\hat n_\mathbf{k}$ and imparts the
opposite momentum to the impurity. 

The LLP transformation $\hat U=\exp(-i\hat{\bm R}\cdot\hat{\bm P}_{\rm b})$ eliminates the impurity coordinate by transforming the system into the comoving frame of the impurity (Fig.~\ref{fig:llp-mpo}~\cite{Lee1953,KainLing2017,Qu2026}.
In the sector of fixed total momentum $\bm P$, the LLP-transformed
Hamiltonian $\hat U^\dagger\hat H\hat U$ takes the form
\begin{equation}
\begin{aligned}
  \hat H_{\bm P}={}&
\frac{(\bm P-\hat{\bm P}_{\rm b})^2}{2M}
+\sum_i \epsilon_i \hat n_i
+\frac{g}{\mathcal V}\sum_{ij}
\hat c_i^\dagger \hat c_j \\
  ={}&\frac{\bm P^2}{2M}+\sum_i\left(\epsilon_i-\frac{\bm P\cdot\bm k_i}{M}\right)
  \hat n_i \\
  &+\frac{1}{2}\sum_{i,j}^NK_{ij}\hat n_i\hat n_j
  +\sum_{i,j}^NT_{ij}\hat c_i^\dagger\hat c_j ,
\end{aligned}
\label{eq:fermi_llp}
\end{equation}
where $\hat c_i\equiv\hat c_{\bm k_i}$,
$\hat n_i=\hat c_i^\dagger\hat c_i$, $\epsilon_i=\epsilon_{\bm k_i}$, and $N$ is the total number of momentum modes.
Here, $K_{ij}$ describes the effective density-density
interaction between momentum modes induced by impurity recoil,
while $T_{ij}$ is the amplitude for bath fermion scattering. These two kernels take the form
\begin{equation}
 K_{ij}=\frac{1}{M}\sum_{\mu=1}^d k_{i\mu}k_{j\mu},
 \qquad T_{ij}=\frac{g}{\mathcal V}.
 \label{eq:llp_kernels}
\end{equation}
The key observation is that, despite generating
$\mathcal O(N^2)$ terms, both kernels possess a separable
structure. The recoil kernel is a sum of $d$ outer products
of momentum components, whereas the scattering kernel is
momentum independent. Their ranks are therefore bounded by
$d$ and one, respectively, irrespective of $N$.

This low-rank structure enables an exact and compact MPO
representation. To see this, arrange the $N$ momentum modes $\{\bm k_i\}_{i=1}^N$ along a one-dimensional chain and consider an arbitrary cut partitioning the chain into left and right blocks with bath momenta
$\hat{\bm P}_{\rm L}$ and $\hat{\bm P}_{\rm R}$.
All recoil contributions across the cut combine into
$\hat{\bm P}_{\rm L}\cdot\hat{\bm P}_{\rm R}/M$,
requiring only one MPO channel per spatial direction.
The contact scattering requires two additional channels,
one for each direction of fermion transfer across the cut.
Finally, two channels account for Hamiltonian terms supported
entirely within either block,
$\hat H_{\rm L}\otimes\hat I_{\rm R}$ and
$\hat I_{\rm L}\otimes\hat H_{\rm R}$.
Altogether, the Hamiltonian admits an exact MPO representation
with bond dimension bounded by
\begin{equation} \label{eq:llp_bond_dimension}
  D_{\rm MPO}\le d+4 .
\end{equation}
Remarkably, this bound is independent of both the number and
ordering of momentum modes. The explicit MPO construction is presented in
Appendix~\ref{app:mpo}. The compactness of the LLP-transformed Hamiltonian MPO also holds for a broad class of quantum impurity problems in both lattice and continuum systems whose intermode couplings in the LLP frame admit a finite-rank decomposition independent of the momentum discretization.
Note, however, that the MPS bond dimension required for accurately representing the many-body state is determined by the
entanglement between the momentum modes despite the compact MPO representation of the Hamiltonian.


\begin{figure}[!t]
  \centering
  \includegraphics[width=\columnwidth]{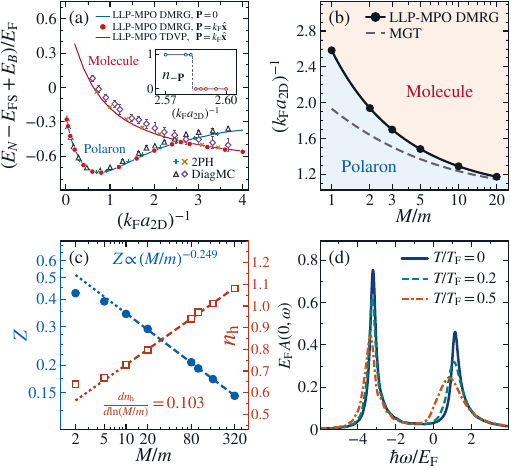}
  \caption{\label{fig:fermi-2d}%
Two-dimensional Fermi polaron. (a) Energies for $M/m=1$ at $\bm P=0$ and $\bm P=k_F$, measured relative to the Fermi sea and shifted by $E_B$.  (b) Polaron--molecule phase boundary as a function of $M/m$. (c) Zero-momentum residue at $(k_Fa_{\rm 2D})^{-1}=1$
and power-law fit over $10\leq M/m\leq320$. (d) Zero-momentum injection spectra for $M/m=1$ and
$(k_Fa_{2D})^{-1}=\sqrt{5}/2$ ($E_B=2.5E_F$) at $T/T_F=0,\,0.2,\,0.5$. See the Supplemental Materials for simulation details.}
\end{figure}

\textit{Two-dimensional Fermi polaron.---}%
We first apply the LLP-MPO representation to locate the polaron--molecule transition for two-dimensional Fermi polarons~\cite{Parish2011,ParishLevinsen2013}. The attractive interaction strength $g$ is related
to the 2D scattering length $a_{\mathrm{2D}}$ via the
Lippmann--Schwinger equation
\begin{equation}
  \frac{1}{g}
  = -\int_{|\mathbf{k}|<k_{\Lambda}}\frac{d^2\bm k}{(2\pi)^2}
  \frac{1}{E_B+k^2/(2m_{\mathrm{r}})} ,
  \label{eq:lippmann_schwinger_2d}
\end{equation} 
where $E_B=1/(2m_{\mathrm{r}}a_{\mathrm{2D}}^2)$ is the vacuum binding
energy,
$m_{\mathrm{r}}=mM/
(m+M)$ denotes the reduced mass, and $k_{\Lambda}$ is the
ultraviolet momentum cutoff.

One can track the polaron-state energy by density matrix renormalization group (DMRG)~\cite{White1992} calculations at different interaction strengths represented by the dimensionless parameter $(k_F a_{2D})^{-1}$ while fixing the total momentum $\bm P=0$~\cite{Qu2026}. To track the molecule-state energy, we prepare  an impurity--fermion pair at rest and a hole at $-\bm P=-k_F\hat{x}$ and then evolve this state using the time-dependent variational principle (TDVP)~\cite{Haegeman2016} and Fourier transform its autocorrelation. Owing to its large overlap with the dressed molecule, the dominant peak in the resulting spectrum gives the molecule-state energy. The resulting molecular and polaronic energies shown in Fig.~\ref{fig:fermi-2d}(a) are in excellent agreement with variational calculations with up to two particle--hole pairs (2PH)~\cite{ParishLevinsen2013,Peng2021} and diagrammatic Monte Carlo (DiagMC) results~\cite{Vlietinck2014}. 

We can identify the polaron-molecule transition by tracking the ground-state energy and  bath fermion occupation while fixing total momentum $\bm P=k_F\hat{x}$. This is because the polaronic and molecular states differ in how the bath carries $\bm P$. On the polaron side, promoting a bath fermion from just inside the Fermi sea to just outside it creates a particle--hole pair with arbitrarily low energy cost. For a suitable choice of the particle and hole momenta, this pair can carry momentum $\bm P$. On the molecular side, the impurity binds a fermion to form a pair at rest. The hole left
at $-\bm P$ then carries the entire momentum~\cite{Peng2021,Qu2026}. The ground-state energy at $\bm P=k_F\hat{x}$ follows the lower one of these two branches as shown in Fig.~\ref{fig:fermi-2d}(a). The kink in the ground-state energy and an abrupt drop in bath fermion occupation $n_{\bm{-P}}$ from 1 to 0 at $(k_F a_{2D})^{-1}\simeq2.58$ signify the polaron-molecule transition, close to the estimate $(k_F a_{2D})^{-1}\simeq2.63$ according to the polaron-molecule energy crossing. 

Next, we obtain the polaron--molecule phase diagram in Fig.~\ref{fig:fermi-2d}(b) by identifying, for each mass ratio $M/m$, the value of $(k_F a_{\rm 2D})^{-1}$ at the kink in the ground-state energy. 
The polaron--molecule transition shifts toward weaker attraction with increasing impurity mass~\cite{Parish2011}. Interestingly, the critical interaction strength obtained from LLP-MPO DMRG systematically exceeds that predicted by recent mass-gap theory (MGT)~\cite{Chen2025}
. This indicates that residual recoil-induced correlations neglected by MGT favor the polaronic state relative to the molecular one. The discrepancy  progressively diminishes in the heavy-impurity limit, consistent with the decreasing importance of recoil-induced correlations beyond MGT.

The heavy-impurity limit provides a stringent test of
LLP-MPO, as Anderson's orthogonality catastrophe involves
the proliferation of low-energy particle--hole excitations.
Figure~\ref{fig:fermi-2d}(c) illustrates the onset of
Anderson orthogonality through two complementary
observables: the quasiparticle residue
$Z=|\langle\mathrm{FS}|\Psi_{\bm 0}\rangle|^2$,
given by the squared overlap between the zero-momentum
polaron ground state and the noninteracting Fermi sea
in the LLP frame, and the mean number of holes
$n_h=\sum_{|\bm q|<k_F}(1-\langle n_{\bm q}\rangle)$
below the Fermi surface.
Fits over $10\leq M/m\leq320$ yield
$Z\propto(M/m)^{-0.249}$ and
$\frac{dn_h}{d\ln(M/m)}=0.103$,
in excellent agreement with the asymptotic predictions
of MGT for the power-law exponent and logarithmic
slope, $1/4$ and $1/\pi^2$, respectively~\cite{SM}.

Remarkably, momentum-space entanglement decreases
with increasing impurity mass despite the proliferation
of particle--hole excitations associated with Anderson
orthogonality. Indeed, even a Fock state containing
arbitrarily many particle--hole excitations carries
no entanglement between momentum modes.
The observed reduction in entanglement is consistent
with the suppression of recoil-induced correlations
between bath fermions, whereas light impurities
favor strongly correlated momentum configurations
associated with trimer and tetramer formation
(see Appendix~E).


Lastly, we investigate the zero and finite temperature impurity spectral
function $A(\bm{0},\omega)$, which corresponds to the
zero-momentum injection spectrum in the single-impurity
limit~\cite{Liu2020} and whose linewidth has been challenging to accurately compute~\cite{Massignan2026}. We inject an impurity at rest into a thermally purified Fermi gas at fixed density, evolve the state with TDVP, and
Fourier transform the impurity Green's function.
For $M=m$ and $E_B=2.5E_F$, the coupling $(k_F a_{2D})^{-1}\simeq1.12$ lies
on the polaron side of the transition. As shown in Fig.~\ref{fig:fermi-2d}(d), the spectrum
exhibits two well-resolved resonances corresponding to
the attractive and repulsive polaron branches. With increasing temperature, both polaron resonances broaden and exhibit a redshift, which is more pronounced for the
repulsive branch. Similar thermal redshifts have been
reported in finite-temperature studies of two-dimensional
exciton polarons~\cite{Tiene2023}.

\textit{Strongly driven Fermi polaron.---}
In a recent experiment, Vivanco \textit{et al.}~\cite{Vivanco2025}
used a radio-frequency (RF) field to coherently couple two
hyperfine states of an impurity in a three-dimensional
$^{6}$Li Fermi gas. The impurity in $|\!\downarrow\rangle$ and 
$|\!\uparrow\rangle$ interacts weakly and at unitarity with
the bath, respectively. In the rotating frame, the
rotating-wave approximation gives the driven polaron Hamiltonian
\begin{equation}
  \hat H_{\rm rot}=
  \begin{pmatrix}
    \hat H_{\bm P}(g_\uparrow) & \hbar\Omega_0/2\\
    \hbar\Omega_0/2 & \hat H_{\bm P}(g_\downarrow)+\hbar\Delta
  \end{pmatrix},
  \label{eq:driven_rotating}
\end{equation}
where $\Delta=\omega_{\rm hf}-\omega_{\rm rf}$ is the
detuning of the RF field from the bare hyperfine
transition frequency. The bare Rabi frequency $\Omega_0$,
proportional to the RF field amplitude, characterizes
the drive strength and corresponds to the frequency
of resonant Rabi oscillations in the absence of the bath.  The
driven Hamiltonian retains an exact MPO representation
with bond dimension $D_{\rm MPO}\leq d+5$~\cite{SM}.

For equal mass balance $M=m$, the spin-dependent contact interactions are renormalized according to
\begin{equation}
  \frac{1}{g_\sigma}
  =\frac{m}{4\pi\hbar^2}
  \left(\frac{1}{a_{\sigma B}}
  -\frac{2k_\Lambda}{\pi}\right),
\end{equation}
where $a_{\sigma B}$ is the $s$-wave scattering length
between the impurity in state $|\sigma\rangle$ and
the bath atoms. Following the experiment, we set
$k_Fa_{\downarrow B}=0.16$ and $a_{\uparrow B}^{-1}=0$.

\begin{figure}[!t]
  \centering
  \includegraphics[width=0.8\columnwidth]{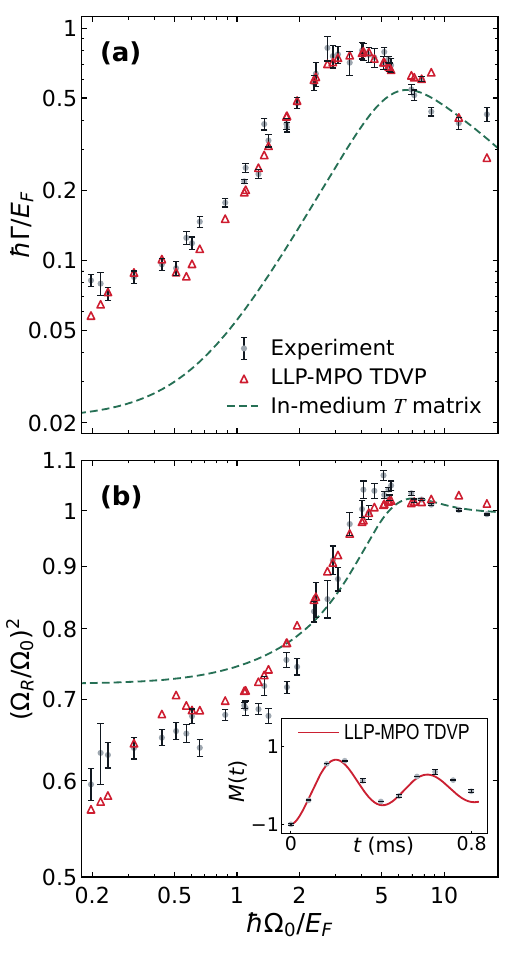}
  \caption{\label{fig:driven_benchmark}%
  (a) Damping rate and (b) squared Rabi frequency ratio
  for the strongly driven Fermi polaron experiment. The inset shows measured $M(t)$ and simulations at $\chi= 512$ TDVP for
  $\hbar\Omega_0/E_F=0.51$.}
\end{figure}

At resonance, defined by the detuning $\Delta_0$ at
which the steady-state impurity magnetization vanishes,
the authors extracted the damping rate $\Gamma$ and
the renormalized Rabi frequency $\Omega_R$ by fitting
the time-dependent impurity magnetization to
\begin{equation}
  \mathcal{M}(t)=-e^{-\Gamma t/2}\cos(\Omega_R t).
\end{equation}
The measured damping rate first increases with the drive, peaks near $\hbar\Omega_0 \simeq 3E_F$, and then decreases
at stronger drives (see Figure~\ref{fig:driven_benchmark}(a)). The diagrammatic in-medium $T$-matrix theory~\cite{Vivanco2025,HuLiu2023} captures this nonmonotonic behavior
but substantially underestimates $\Gamma$ at weak and
intermediate drive, calling for a controlled theoretical framework.
In contrast, our real-time LLP-MPO TDVP simulations of the magnetization dynamics show excellent agreement with the experimental measurements, reproducing both the damping rate and renormalized Rabi frequency [Fig.~\ref{fig:driven_benchmark}(b)]. The improvement over
in-medium $T$-matrix theory is particularly pronounced
for $\hbar\Omega_0\leq 5E_F$.

It is worth mentioning that somehow a simpler two-body $T$-matrix approximation
reproduces the measured damping rate remarkably well, although it exhibits appreciable deviations from the measured Rabi frequency at weak drives~\cite{Vivanco2025}. Our direct real-time simulations quantitatively reproduce both observables without adjustable parameters or assumptions relating Rabi damping to the quasiparticle spectral linewidth.

\begin{figure*}[!t]
  \centering
  \includegraphics[width=\textwidth]{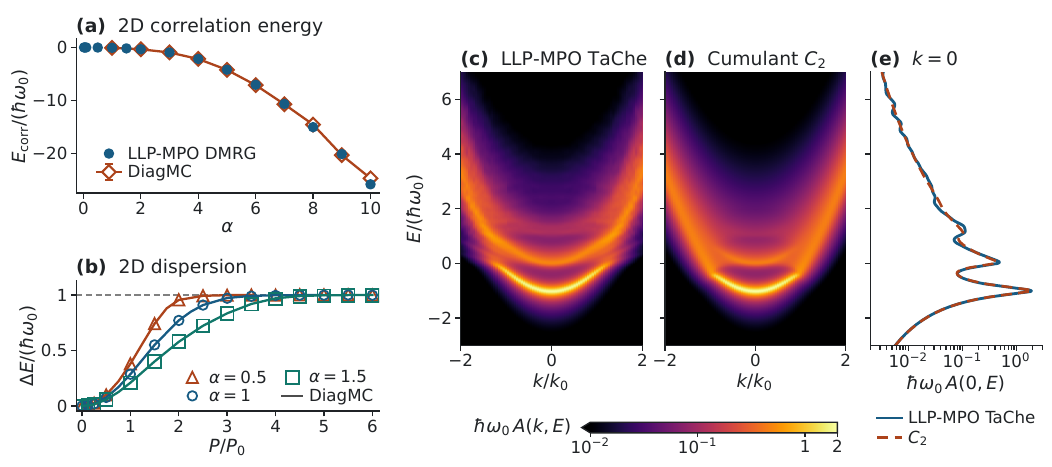}
  \caption{\label{fig:frohlich-benchmark-spectra}%
  Fr\"ohlich polarons. (a) Two-dimensional correlation energy
  $E_{\rm corr}=E_0(0)-E_{\rm CS}$ relative to the coherent state
  at the same cutoff. (b) Dispersion $\Delta E=E_0(P)-E_0(0)$
  with $P_0=\sqrt{M\hbar\omega_0}$. Reference data in (a),(b)
  are from Ref.~\cite{Hahn2018}. (c),(d) Three-dimensional
  electron-addition spectra from LLP--MPO TaChe and the second-order
  cumulant $C_2$ at $T=0$, $\alpha=1$, and Lorentzian half-width
  $\eta=0.10\hbar\omega_0$, with $k_0=\sqrt{2M\omega_0/\hbar}$.
  (e) Cuts at $k=0$.}
\end{figure*}



\textit{Fr\"ohlich polarons.---}%
To demonstrate the versatility of our LLP-MPO framework, we now turn to Fr\"ohlich polarons, described by an electron of band mass $M$ coupled to longitudinal optical
phonons~\cite{Frohlich1954}. The LLP Hamiltonian reads
\begin{equation}
  \hat H^{\rm Fr}_{\bm P}=
  \frac{(\bm P-\hat{\bm P}_{\rm ph})^2}{2M}
  +\sum_{\bm q}\!\left[\hbar\omega_0\hat n_{\bm q}
  +V_{\bm q}(\hat b^\dagger_{\bm q}+\hat b_{\bm q})\right],
  \label{eq:frohlich-llp}
\end{equation}
where $\hat{\bm P}_{\rm ph}=\sum_{\bm q}\hbar\bm q\,\hat n_{\bm q}$ with
$\hat n_{\bm q}=\hat b^\dagger_{\bm q}\hat b_{\bm q}$ is the total phonon momentum, and
$|V_{\bm q}|^2\propto\alpha/q^{d-1}$ with dimensionless
$\alpha$ is the electron-phonon coupling strength. In the impurity frame the linear electron-phonon coupling creates or
annihilates a phonon on a single site of the chain. The two fermionic scattering channels
in Eq.~\eqref{eq:llp_bond_dimension} thus drop out, leaving
$D_{\rm MPO}\le d+2$ for any local phonon occupation cutoff.

In two dimensions, the polaron energy from LLP-MPO DMRG calculations agrees closely with DiagMC~\cite{Hahn2018} [Fig.~\ref{fig:frohlich-benchmark-spectra}(a)]. We also reproduce the flattening of the polaron dispersions at different $\alpha$ and their saturation at the one-phonon threshold [Fig.~\ref{fig:frohlich-benchmark-spectra}(b)].

To demonstrate the scalability of our framework,  we compute the electron-addition spectrum in three dimensions, with the recently developed tangent-space Chebyshev method (TaChe)~\cite{yang2026} ,
\begin{equation}
  A(\bm k,E)=-\frac{1}{\pi}\operatorname{Im}
  \bra{0}(E+i\eta-\hat H^{\rm Fr}_{\hbar\bm k})^{-1}\ket{0}.
  \label{eq:frohlich-spectrum}
\end{equation}
Remarkably, in three dimensions, the resulting MPO
has a bond dimension of only five, allowing us to
treat $7168$ phonon momentum modes without imposing
a global cutoff on the total phonon number.
The spectrum in Fig.~\ref{fig:frohlich-benchmark-spectra}(c) exhibits similar quasiparticle branch and phonon satellites with the second-order cumulant approximation(Fig.~\ref{fig:frohlich-benchmark-spectra}(d))~\cite{Kandolf2022,Lihm2026}. At zero momentum, the quasiparticle
peak and the first phonon satellite agree closely between two methods [Fig.~\ref{fig:frohlich-benchmark-spectra}(e)].

\textit{Conclusions and outlook.---}%
We have shown that momentum conservation and the
low-rank structure of impurity-induced interactions
enable exact and compact MPO representations of mobile
quantum impurity Hamiltonians in two and three dimensions.
The resulting LLP-MPO framework provides a unified
approach to equilibrium properties, finite-temperature
spectra, and nonequilibrium dynamics without imposing
a global cutoff on the number of bath excitations.
Our direct real-time simulations of strongly driven
Fermi polarons quantitatively reproduce both the
experimentally measured Rabi frequency and the
nonmonotonic damping rate, including regimes where
the in-medium $T$-matrix theory substantially
underestimates the damping.

The applicability of the LLP-MPO framework extends
well beyond the models considered here.
Promising applications include magnon, Holstein,
Su--Schrieffer--Heeger, Rydberg, and Bose
polarons~\cite{Camargo2018,Schmidt2018,Grusdt2025,
Su1979,Marchand2010,Holstein1959}, mobile impurities
in BCS superfluids~\cite{BCSImpurity}, Kondo
polarons~\cite{MobileKondo}, and polaritons in
Bose--Einstein condensates~\cite{PolaritonBEC}.

An exciting prospect is to extend the LLP-MPO
framework to first-principles studies of polarons
in solids. Recent advances in the low-rank compression
of electron--phonon interactions~\cite{Luo2024}
suggest that compact MPO representations may also
be achievable for realistic material Hamiltonians.
Combining such representations with first-principles
electronic band structures, phonon dispersions, and
electron--phonon matrix elements could enable
nonperturbative simulations of polaron formation
and dynamics in real materials~\cite{Luo2025}.

\textit{Data Availability.---} The main source code, as well as the data of this work, will be publicly available after publication.

\textit{Acknowledgment.---}%
We acknowledge support from the National Natural Science Foundation of China under Grant Nos. T2350009 and 22433007, the Guangdong Basic and Applied Basic Research Foundation under Grant No. 2024A1515011185, the Shenzhen Science and Technology Program under Grant No. KQTD20240729102028011, and the Guangdong Basic Research Center of Excellence for Aggregate Science. F.C. acknowledges support from the University Development Fund of The Chinese University of Hong Kong, Shenzhen under Grant No.~UDF01004416. The authors acknowledge the High Performance Computing Center at The Chinese University of Hong Kong, Shenzhen, for providing computational resources.
We used OpenAI’s GPT Sol and Astra to assist with code development and language refinement. All AI-assisted contributions were made under our direction and carefully reviewed by us. We take full responsibility for the content of this Letter.

\bibliography{references}

\section*{End Matter}
\appendix
\setcounter{secnumdepth}{1}
\section{Local tensors for the LLP Hamiltonian}
\label{app:mpo}

\textit{Example 1. Fermi polaron.---}%
In Eq.~\eqref{eq:fermi_llp}, recoil couples every pair of
momentum modes, and the contact interaction transfers a fermion
between any two modes. Both terms admit a compact MPO.

To make this explicit, we define $\hat{\bm q}_i=\bm k_i\hat n_i$ and $\gamma=g/\mathcal V$, and express the fermionic
operators through the Jordan--Wigner transformation, $\hat c_i=(\prod_{j<i}\hat F_j)\hat f_i$, where
$\hat f_i=\ket{0}_i\bra{1}_i$ acts locally and $\hat F_i=\hat I_i-2\hat n_i$ is the local parity operator.
The local MPO tensor is then given by
\begin{equation}
    \hat W_i=
    \begin{pmatrix}
        \hat I_i & \hat{\bm q}_i^{\mathsf T}
        & \hat f_i^{\dagger} & \hat f_i & \hat h_i\\
        0 & \hat I_i\mathbf{1}_d & 0 & 0
        & \hat{\bm q}_i/M\\
        0 & 0 & \hat F_i & 0 & \gamma\hat f_i\\
        0 & 0 & 0 & \hat F_i & \gamma\hat f_i^{\dagger}\\
        0 & 0 & 0 & 0 & \hat I_i
    \end{pmatrix},
    \label{eq:llp_mpo}
\end{equation}
where $\hat{\bm q}_i$ is a column vector, $\mathbf{1}_d$ is the $d$-dimensional identity matrix,
and the single-mode contribution is
\begin{equation}
    \hat h_i=\left(\epsilon_{\bm k_i}+\gamma
    +\frac{\bm k_i^2-2\bm P\cdot\bm k_i}{2M}
    \right)\hat n_i.
    \label{eq:llp_local}
\end{equation}
Contracting the first and last virtual indices with unit vectors $\bm e_1$ and $\bm e_{d+4}$ gives
\begin{equation}
    \hat H_{\bm P}-\frac{\bm P^2}{2M}
    =\bm e_1^{\mathsf T}\hat W_1\cdots\hat W_N\bm e_{d+4}.
    \label{eq:contraction}
\end{equation}
The scalar offset can be absorbed into the first local term. The $d$ recoil channels and two fermionic
scattering channels, together with the two boundary channels, give the exact upper bound
$D_{\rm MPO}\le d+4$ in Eq.~\eqref{eq:llp_bond_dimension}.
In particular, bond dimensions of six and seven suffice in two and three dimensions, respectively, regardless of the number of momentum modes.

\textit{Example 2. Fr\"ohlich polaron.---}%
For phonon mode $i$ with wave vector $\bm q_i$, write
$\hat n_i=\hat b_i^\dagger\hat b_i$,
$\hat{\bm\pi}_i=\hbar\bm q_i\hat n_i$, and
$\hat{\bm P}_{\rm ph}=\sum_i\hat{\bm\pi}_i$.
The LLP transformation
$\hat U=\exp(i\hat{\bm r}\cdot\hat{\bm P}_{\rm ph}/\hbar)$
cancels the phase of the electron--phonon vertex,
\begin{equation}
 \hat U\bigl(V_i e^{-i\bm q_i\cdot\hat{\bm r}}
 \hat b_i^\dagger+\mathrm{H.c.}\bigr)\hat U^\dagger
 = V_i\hat b_i^\dagger+V_i^*\hat b_i .
 \label{eq:mpo_vertex}
\end{equation}
Only recoil couples distinct modes. Expanding $(\bm P-\hat{\bm P}_{\rm ph})^2/(2M)$ gives equation~\eqref{eq:frohlich-llp}.

Since the vertex acts on one mode at a time, the two transfer channels in Eq.~\eqref{eq:llp_mpo} drop out. The local tensor is
\begin{equation}
 \hat W_i^{\rm ph}=
 \begin{pmatrix}
  \hat I_i & \hat{\bm\pi}_i^{\mathsf T} & \hat h_i^{\rm ph}\\
  0 & \hat I_i\mathbf 1_d & \hat{\bm\pi}_i/M\\
  0 & 0 & \hat I_i
 \end{pmatrix}.
 \label{eq:mpo_ph}
\end{equation}
Its vector block generates $\hat{\bm\pi}_i\cdot\hat{\bm\pi}_j/M$ for each $i<j$. Hence
\begin{equation}
 \hat H_{\bm P}^{\rm Fr}-\frac{\bm P^2}{2M}
 =\bm e_1^{\mathsf T}\hat W_1^{\rm ph}\cdots
 \hat W_N^{\rm ph}\bm e_{d+2}.
 \label{eq:mpo_ph_contraction}
\end{equation}
The bound $D_{\rm MPO}\le d+2$ gives four channels in two dimensions and five in three, independently of the number of phonon modes and the local occupation cutoff.

\section{Mass-gap theory in two dimensions}
\label{app:mgt}

At $\bm P=0$, mass-gap theory (MGT)~\cite{Chen2025} neglects the residual two-body term in Eq.~\eqref{eq:fermi_llp}, leaving the single-particle dispersion
\begin{equation}
  \tilde\epsilon_k =
  \begin{cases}
    (1-r)\epsilon_k, & k<k_F,\\
    (1+r)\epsilon_k, & k>k_F,
  \end{cases}
  \qquad r=\frac{m}{M}.
  \label{eq:mgt_dispersion}
\end{equation}
For a particle--hole excitation $\bm h\to\bm k$, MGT replaces
the recoil energy $|\bm k-\bm h|^2/(2M)$ by $(k^2+h^2)/(2M)$.

Contact scattering produces an in-gap state whose energy $E_g$
satisfies $1/g=\mathcal V^{-1}\sum_{\bm k}(E_g-\tilde\epsilon_k)^{-1}$.
In MGT, $E_{\mathrm{mol}}-E_{\mathrm{pol}}=E_g-E_F$, so the
polaron--molecule transition occurs at $E_g=E_F$.
At this crossing, eliminating $g$ using
Eq.~\eqref{eq:lippmann_schwinger_2d} gives
\begin{equation}
  \int\!\frac{d^2\bm k}{(2\pi)^2}
  \left[\frac{1}{E_B+k^2/(2m_{\mathrm r})}
  +\frac{1}{E_F-\tilde\epsilon_k}\right]=0.
  \label{eq:mgtint}
\end{equation}
Splitting the radial integral at $k_F$ gives
$\ln(E_B/E_F)=-2r\ln r/(1-r)$.
With $x=(k_Fa_{\mathrm{2D}})^{-1}$ and $E_B/E_F=(1+r)x^2$,
we obtain the phase boundary shown by the dashed line in
Fig.~\ref{fig:fermi-2d}(b),
\begin{equation}
  x_c^{\mathrm{MGT}}=\frac{r^{-r/(1-r)}}{\sqrt{1+r}}.
  \label{eq:mgt}
\end{equation}

\section{Momentum-space discretization}
\label{app:momentum_grid}

Since each bath momentum mode corresponds to an MPS site, a uniform momentum grid becomes costly when both fine low-energy resolution and a large ultraviolet cutoff are
required. We therefore adapt the momentum discretization to the characteristic energy scales of each system.

For Fermi polarons, particle--hole excitations can carry finite momentum at arbitrarily low energy near the Fermi surface. We thus concentrate radial nodes on both sides of $k_F$, while retaining high-momentum modes to account
for short-range correlations. In Fig.~\ref{fig:fermi-2d},
we use a polar grid with uniformly spaced azimuthal angles
and a cutoff $k_{\rm cut}=20k_F$. We use an $80\times24$ grid with logarithmic radial discretization.  In
Fig.~\ref{fig:driven_benchmark}, we use a $20\times6\times6$ spherical grid with $k_{\rm cut}=6k_F$, combining fine radial spacing near the Fermi surface with geometric spacing at large momenta.

For Fr\"ohlich polarons, the characteristic momentum $k_0=\sqrt{2M\omega_0/\hbar}$ is set by the balance between the electron recoil energy and the optical phonon energy.
We distribute radial nodes uniformly in $\arctan(q/k_0)$, which provides fine resolution at small and intermediate momenta while efficiently sampling the high-momentum tail.
In Fig.~\ref{fig:frohlich-benchmark-spectra}, the two- and
three-dimensional MPS calculations use $100\times20$ and
$56\times128$ momentum grids with cutoffs $q_{\rm cut}/k_0\simeq42.43$ and $56.57$, respectively.
We place opposite momenta $\bm q$ and $-\bm q$ on adjacent MPS sites to keep zero-total-momentum phonon pairs local along the chain, ordering the pairs by increasing $q$.

\section{Molecular spectrum}%
We demonstrate how we find the molecular spectrum using TDVP. At $\bm P=k_F\hat{\bm x}$, we remove a fermion from the occupied mode $\bm h$ closest to $-\bm P$. The hole carries momentum $-\bm h$, leaving the impurity--fermion pair nearly at rest,
$\bm Q=\bm P+\bm h\simeq\bm 0$. In the LLP frame we prepare
\begin{equation}
  |\Phi\rangle=\sum_{k>k_F}\varphi_{\bm k}\,
  \hat c^\dagger_{\bm k}\hat c_{\bm h}|{\rm FS}\rangle ,
  \label{eq:mol-probe}
\end{equation}
where $\varphi_{\bm k}$ is the normalized lowest eigenvector of
the two-body Hamiltonian restricted to empty bath modes,
\begin{equation}
  \left[\epsilon_{\bm k}+\frac{|\bm Q-\bm k|^2}{2M}\right]\!
  \varphi_{\bm k}
  +\sum_{k'>k_F} V_{\bm k\bm k'}\varphi_{\bm k'}
  =\lambda_{\bm Q}\varphi_{\bm k}.
  \label{eq:mol-cooper}
\end{equation}
Here $V_{\bm k\bm k'}=g\sqrt{W_{\bm k}W_{\bm k'}}$, with $W_{\bm k}$ the quadrature weights for $d^2k/(2\pi)^2$.

We evolve $|\Phi\rangle$ under Hamiltonian~\eqref{eq:fermi_llp} using two-site TDVP with $\chi_{\max}=128$. From the return amplitude $C(t)=\langle\Phi|e^{-i(\hat H_{\bm P}-E_{\rm FS})t}|\Phi\rangle$
we obtain the spectrum
\begin{equation}
  A_{\rm M}(E)=\frac{1}{\pi}\operatorname{Re}
  \int_0^{64/E_F}dt\,e^{(iE-\eta)t}C(t),
  \label{eq:mol-spectrum}
\end{equation}
with $\eta=0.09E_F$. Each eigenstate $|n\rangle$ contributes with weight $|\langle n|\Phi\rangle|^2$. We locate its maximum $E_{\rm pk}$ by quadratic interpolation and plot $(E_{\rm pk}+E_B)/E_F$ in Fig.~\ref{fig:fermi-2d}(a).

\begin{figure*}[t]
  \centering
  \includegraphics[width=\textwidth]{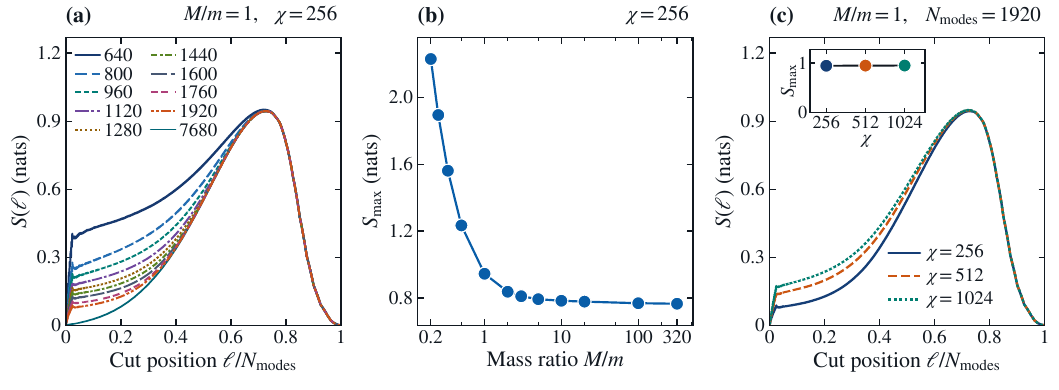}
  \caption{\label{fig:mps-entanglement}%
  Bipartite entanglement of the two-dimensional Fermi polaron
  in the LLP frame at $K=0$ and $(k_Fa_{\rm 2D})^{-1}=1$.
  The log-polar grid has 80 radii, $N_\theta$ angles, and a
  cutoff of $20k_F$.
  (a) Von Neumann entropy across bond $\ell$ at $M=m$ for
  the indicated numbers of modes $N_{\rm modes}=80N_\theta$.
  (b) Peak entropy versus mass ratio.
  Panels (a) and (b) use $\chi=256$.
  (c) Entropy profiles and their maxima (inset) at $M=m$
  for three MPS bond dimensions.
  Panels (b) and (c) use 1920 modes.}
\end{figure*}

\section{Momentum-space entanglement for 2D Fermi polarons}
\label{app:mps-entanglement}

Starting at the Fermi circle, we place particle and hole modes of equal azimuth on adjacent MPS sites. For each cut $\ell$, we compute the von Neumann entropy $S(\ell)=-\operatorname{Tr}(\rho_\ell\ln\rho_\ell)$, where $\rho_\ell$ is the reduced density matrix of the first $\ell$ modes in the variational ground state.

At equal masses, the maximum entropy $S_{\max}=\max_\ell S(\ell)$ is nearly independent of the
number of momentum modes [Fig.~\ref{fig:mps-entanglement}(a)].
At $\chi=256$, increasing $N_{\rm modes}$ from $640$ to $7680$ changes $S_{\max}$ by only $0.7\%$. All ten profiles peak near $\ell/N_{\rm modes}=0.73$.

Light polarons exhibit stronger momentum-space entanglement [Fig.~\ref{fig:mps-entanglement}(b)].
At $\chi=256$, $S_{\max}$ reaches $2.23$ nats for $M/m=0.2$,
more than twice its equal-mass value of $0.95$ nats, and remains below $0.8$ nats for $M/m\geq5$.
This enhancement is consistent with the $1/M$ dependence of the recoil term
$\hat{\bm P}_{\rm L}\cdot\hat{\bm P}_{\rm R}/M$ that couples the bath momenta across the cut.

At equal masses, $S_{\max}$ remains essentially unchanged as the MPS bond dimension $\chi$ increases
[Fig.~\ref{fig:mps-entanglement}(c)].

\end{document}